\documentclass{ieeeaccess}
\usepackage{cite}
\usepackage{amsmath,amssymb,amsfonts}
\usepackage{algorithmic}
\usepackage{graphicx}
\usepackage{textcomp}
\usepackage{soul}
\usepackage{xcolor}
\usepackage[htt]{hyphenat}
\usepackage{textcomp}
\usepackage{textgreek}

\sethlcolor{yellow}

\def\BibTeX{{\rm B\kern-.05em{\sc i\kern-.025em b}\kern-.08em
    T\kern-.1667em\lower.7ex\hbox{E}\kern-.125emX}}
\begin{document}
\history{Date of publication xxxx 00, 0000, date of current version xxxx 00, 0000.}
\doi{xx.xxxx/xxx.2026.DOI}

\title{Direct Comparison of Cryogenic Split C-V and Hall Effect Mobilities in Si-based Quantum Computing Platforms}
\author{\uppercase{O. Daoudi}\authorrefmark{1},
\uppercase{J. Pelloux-Prayer}\authorrefmark{1},
\uppercase{A. Comiti}\authorrefmark{1},
\uppercase{R. Lethiecq}\authorrefmark{1},
\uppercase{E. Nowak}\authorrefmark{1},
\uppercase{B. Cardoso Paz}\authorrefmark{1},
and \uppercase{G. A. Elbaz}\authorrefmark{1}}

\address[1]{Quobly, Grenoble, France}

\markboth
{Daoudi \headeretal: Direct Comparison of Cryogenic Split C-V and Hall Effect Mobilities in Si-based Quantum Computing Platforms}
{Daoudi \headeretal: Direct Comparison of Cryogenic Split C-V and Hall Effect Mobilities in Si-based Quantum Computing Platforms}

\corresp{Corresponding author: G. A. Elbaz (e-mail: giselle.elbaz@quobly.io).}

\begin{abstract}
We present for the first time a direct comparison between the Hall Effect and Split C-V by performing Split C-V directly on Hall bars. Using a commercially available FD-SOI (Fully Depleted Silicon-On-Insulator) platform, we study a common, industrial, high-$\kappa$/metal gate stack and confirm that the differences typically observed between the two techniques at room temperature are not related to device design but that wafer-level Split C-V performed on Hall bars reproduce the results of standard MOSFETs (Metal-Oxide-Semiconductor Field-Effect Transistors) co-integrated in-die on the same wafer. We further show that, contrary to room temperature, the two methods converge at cryogenic temperatures, even at low carrier densities (0.5~-~3~\texttimes ~10\textsuperscript{12}~cm\textsuperscript{-2}), irrespective of the device type studied. Moreover, variable-temperature Split C-V on the die-level not only correctly reproduces information about the gate stack that is observable via the Hall Effect but can also be extended to provide a close estimation of cryogenic 300~mm wafer-level carrier mobility vs. inversion carrier density as a function of back-gate bias. Together, these results provide a path towards a viable process monitor for both Si-qubit and cryoelectronic gate-stack engineering, where improvements in current POR (Process Of Record) MOSFET material quality and interfaces will be crucial to reliable performance.
\end{abstract}


\titlepgskip=-15pt

\maketitle

\section{Introduction}
\label{sec:introduction}
\PARstart{E}{ffective} carrier mobility ($\mu_{eff}$) is widely used to evaluate material and interface quality in transistors \cite{Takagi1994, NIST_2009, tan_mejo_2007}. Wafer-level electrical monitoring of such qualities at relevant cryogenic temperatures is necessary to fully understand the effects of different processes and materials during the development of Si-based cryoelectronic and qubit technologies. The low-temperature effective mobility in Si MOSFETs (Metal-Oxide-Semiconductor Field-Effect Transistors) is limited by surface roughness scattering in the moderate-to-high inversion regime \cite{tan_mejo_2007}, which in turn limits the ON-state current of transistors within circuits \cite{Beckers_ESSDERC_2017, Ferraris_2024}. As for Si spin qubits, it has been shown that the gate-to-channel interface plays a crucial role in qubit performance. Simulations suggest that surface roughness is responsible for reduced valley splitting and that both surface roughness and defects or traps within or at the interface of the gate oxide modify the quantum dot (QD) position and shape, resulting in increased variability in Rabi and Larmor frequencies, as well as exchange coupling \cite{Martinez2022, Cifuentes2024}. As Si spin qubits move towards the large-scale and monolithic integration that they promise \cite{2018_charbon, 2026_IEDM_Arnaud}, overcoming these material challenges becomes increasingly important. Gate stack improvements to reduce disorder, interface trap density ($D_{it}$), and process damage have all shown improved QD performance and have gone hand-in-hand with improved Hall Effect carrier mobility \cite{Elsayed2024, Pillarisetty2021, 2026_arxiv_JPP, 2026_arXiv_Dzurak}.

\par The Hall Effect directly measures mobility as a function of carrier density ($N_{inv}$) within a semiconductor and, albeit not impervious, it is less susceptible to error. However, this method has many device design and setup constraints, is time-consuming, and although some efforts have been made at room temperature \cite{NIST_2009}, it is not easily scalable to the wafer level. MOSFET mobility at the industrial scale therefore typically relies on models of the drain current ($I_{DS}$) alone or on a combination with gate-to-channel capacitance ($C_{GC}$) to determine $\mu_{eff}$. This estimation often neglects contributions to $I_{DS}$ from access resistance, gate leakage or interface traps and is highly sensitive to the model chosen for $N_{inv}$. Split C-V, which calculates $N_{inv}$ from the integral of $C_{GC}$-$V_{GC}$, generally improves $\mu_{eff}$ extractions but can still be subject to error; interface traps, channel resistance, surface potential fluctuations and quantum confinement effects can each modify the $C_{GC}$-$V_{GC}$ curve and propagate to the calculated $\mu_{eff}$ \cite{Hauser1996, Hauser1998, Zhu2004}. These effects are particularly prevalent in ultra-thin gate oxides ($t_{ox}$~<~2~nm) \cite{Hauser1998}, such as those found in commercial 28~nm FD-SOI (Fully-Depleted Silicon-On-Insulator) and 22FDX$^{\text{TM}}$ platforms, both of which are currently being explored for Si spin qubit and cryoelectronics development 
\cite{2024_IEDM_BCP, elbaz_M304, elbaz_eurosoi, 2026_IEDM_Arnaud, TiN_ind_22FDX, 1024_QD_22FDX, bonen_2024, UNSW_NanoLett_2025}.

\par Few direct comparisons of the two methods on the same device can be found, as the $C_{GC}$\mbox{-}$V_{GC}$ of Hall bars can be difficult to acquire. Comparisons are therefore typically performed on different device types, often coming from different masksets \cite{Zhu2004, elbaz_ESSDERC_2023}. In this study we present, for the first time, Split C-V and Hall Effect mobilities both collected on 28~nm FD-SOI Hall bars and compare both of these results to MOSFETs co-integrated on the same mask and wafer as a function of temperature. Particular focus is given to the low-to-moderate $N_{inv}$ carrier density regime, as Split C-V is known to be error-prone subthreshold \cite{Hauser1998, Ghibaudo_SSE_2003}, with marked deviations from room-temperature Hall Effect measurements \cite{Zhu2004, Toriumi_iedm_2006}, and the typical operating voltage range for ultra-thin gate oxides does not generally extend past $\approx$~6~\texttimes ~10\textsuperscript{12}~cm\textsuperscript{-2} at zero back bias, (where $V_{DD}$~=~$V_{GS}$~$\approx$~0.9~V). Whereas room-temperature circuits typically operate at these moderate inversion densities, there is a strong interest in operating cryogenic circuits at as low of a $V_{GS}$ as possible to limit power consumption \cite{NIBHANUPUDI_JXCDC_2021}, as the available cooling power of an average cryostat does not leave much margin \cite{bluefors} and even special designs for high power cryostats cannot deliver more than 100~mW at 500~mK \cite{Doebele_2025}.

One of the advantages of using FD-SOI at cryogenic temperatures is the ability to reduce the circuit operating voltage, and thus its power consumption, by applying a back-gate voltage to the circuit, simultaneously lowering the absolute threshold voltage ($V_{TH}$) and increasing the carrier mobility \cite{2026_IEDM_Arnaud}. We therefore complete this study by exploring the effects of forward back bias (FBB) at cryogenic temperatures. As industrialization is the ultimate goal, we first establish a 300~mm wafer-level baseline at 300~K and 2~K for both Hall bar and MOSFET devices as a function of FBB, using standard supply voltage ranges for this technology (Section~\ref{sec:baseline}), and after comparing the two techniques at the die-level (Section~\ref{sec:comparison}), we both benchmark this work with previous results from the aforementioned commercial platforms as well as discuss several available options for wafer-level estimation of mobility as a function of FBB at cryogenic temperatures (Section~\ref{sec:discussion}).

\section{Device Integration and Design}
\label{sec:devices}
Devices were fabricated on the commercially available 28~nm FD-SOI process node from ST Microelectronics, with their process of record (POR). They are therefore composed of a silicon channel  thickness of 6.5~nm and a buried oxide (BOX) thickness of 25~nm, fabricated on a (100)-oriented handle substrate with a $\langle$100$\rangle$-oriented NSLVT channel (n-type Super-Low Threshold Voltage). A high-$\kappa$/metal gate stack with a measured equivalent oxide thickness (\textit{EOT}) of $\approx$~1.55~nm corresponding to GO1 (Gate Oxide 1) was selected for this study.

\par Two device designs, which were co-integrated on the same wafer and die and therefore fabricated with an identical process flow, are studied: 8-terminal (Bridge-Type) Hall bars (Fig.~\ref{fig:2T_4T}~(a)) and 3-terminal MOSFETs (Fig.~\ref{fig:devices}~(a)). The MOSFETs have a square geometry, with $W$~=~$L$~=~9~\textmu m, whereas the Hall bars have $W$~=~2.7~\textmu m and $L$~=~8.37~\textmu m, with three 0.27~\textmu m wide voltage probes, equally spaced by 2.7~\textmu m, on either side of the channel length. Care was taken to ensure a uniform gate stack across the entire channel, with gate contacts spread across its full length and width, to enable C-V collection. To this end, source and drain contacts also spanned the full width of the Hall bar channel to further minimize RC delay and closely mimic traditional MOSFET design.


\Figure[t!](topskip=0pt, botskip=0pt, midskip=0pt)[width=0.999\columnwidth]{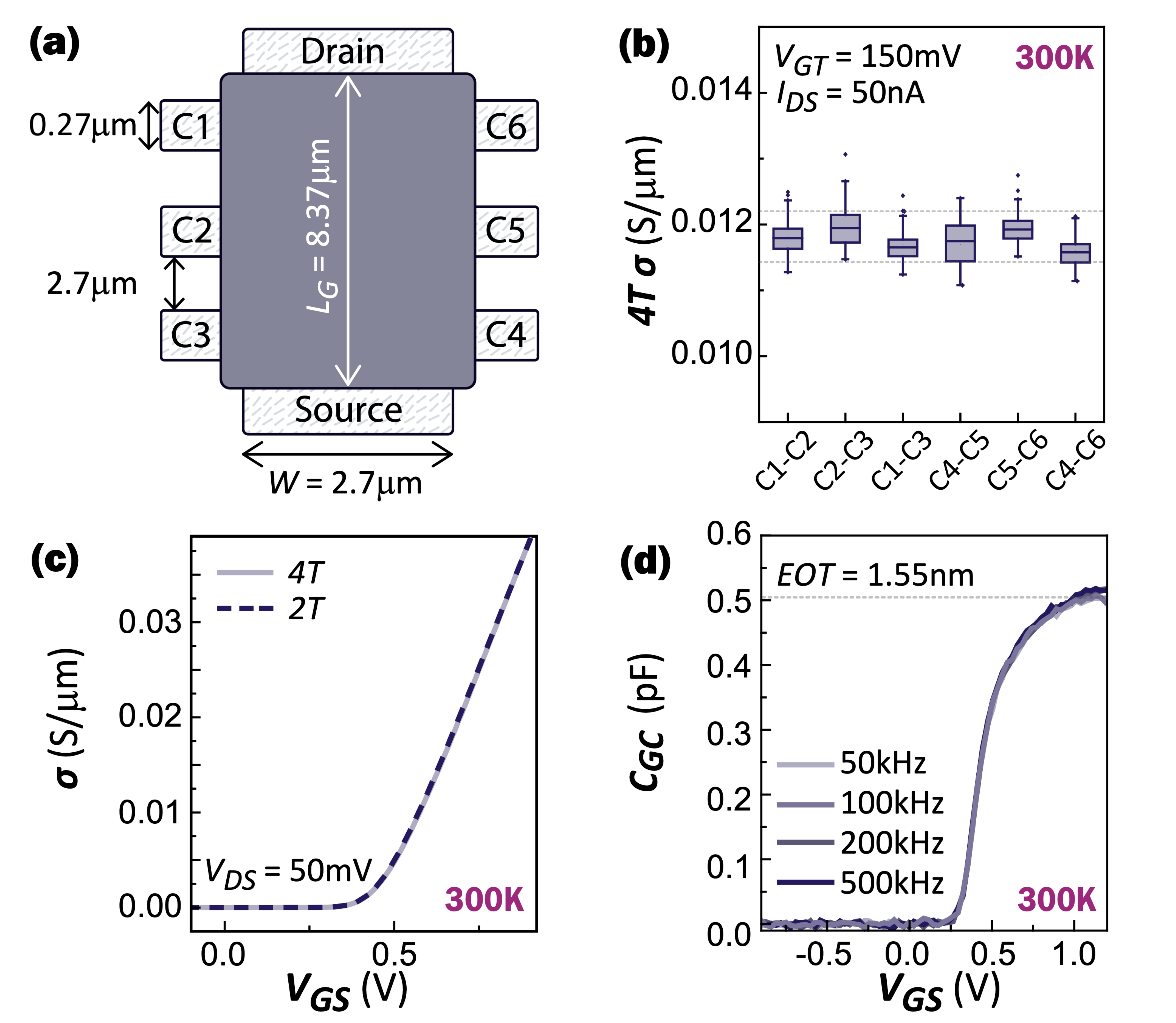}
{(a)~Top-down schematic of Hall bars (b)~Distribution of 4-terminal conductivity (\textit{4T}~$\sigma$) for all 6 contact pairs ($C_{i}$-$C_{j}$) at $V_{GT}$ = $V_{GS}$~-~$V_{TH}$~$\approx$~150~mV and $I_{DS}$~=~50~nA (corresponds to $V_{DS}$~$\approx$~2~mV). Dashed lines added for value extracted from panel (c) at same $V_{GT}$ (c)~Comparison of 2-terminal (\textit{2T}, dashed line) and 4-terminal (\textit{4T}, solid line) conductivity as a function of gate voltage. (d)~Gate-to-channel capacitance ($C_{GC}$) measured at multiple frequencies (50~-~500~kHz).\label{fig:2T_4T}}


\par The Hall bar design was evaluated for both Kelvin probe and C-V functionality. Fig.~\ref{fig:2T_4T}~(b) shows the wafer-level 4-terminal conductivity (\textit{4T}~$\sigma$) extracted at $V_{GT}$~=~150~mV for all sets of contact pairs that could be used to collect the longitudinal voltage drop ($V_{x}$) during the Hall measurement (Fig.~\ref{fig:devices}~(c)), while applying a source-drain current ($I_{DS}$~=~50~nA) that is similar to that in our Hall setup while staying above the measurement limit of the tool. The matched response of all contact pairs confirms similar contact resistances for all 6 probes and that the design distances were respected upon fabrication. This contact check was repeated post dicing and packaging of the Hall bars prior to use in Hall measurements.  We also verify that the Hall bar Split C-V measurements are not dominated by contact resistance, parasitic capacitance or RC delays. Fig.~\ref{fig:2T_4T}~(c) shows that the 2-terminal (\textit{2T}) and 4-terminal (\textit{4T}) conductivities are identical under equivalent bias conditions, confirming that the contact resistance is negligible and can be safely ignored in the Split C-V extraction. Furthermore, the gate-to-channel capacitance ($C_{GC}$) shown in Fig.~\ref{fig:2T_4T}~(d) is independent of measurement frequency over the range 50~-~500~kHz, demonstrating that the channel resistance does not introduce any significant RC delay and therefore, this does not inflate extracted mobilities in the low-$N_{inv}$ regime (sub 3~\texttimes ~10\textsuperscript{12}~cm\textsuperscript{-2}). Finally, using the \textit{EOT} extracted from the MOSFETs, the measured capacitance is consistent with the expected value for a device of these dimensions, validating the reliability of the $C_{GC}$-$V_{GC}$ measurement. 

\section{Methodology and Experimental Setup}
\label{sec:setup}

\par 300~mm wafer-level data was acquired using automated electrical probing at 300~K and at 2~K, whereas die-level, variable-temperature Split C-V measurements were performed in a Lakeshore 6-arm cryogenic probe station. All Split C-V data was acquired using a commercial B1500 semiconductor device parameter analyzer with either an integrated LCR meter or an external Agilent E4980A at a frequency of 100~kHz. Wafer-level $I_{DS}$ data at 2~K were corrected for the cabling resistance ($\approx$ 160~\textOmega) using the method described in \cite{Romanjek_phd}. The associated uncertainty is small enough that it does not introduce measurable variability in the corrected currents presented below. Die-level gate leakage was measured with the B1500 and corrections to $I_{DS}$ in the Split C-V data were performed. The largest effect was observed in the slope of $\mu_{eff}$-$N_{inv}$ above 7~\texttimes ~10\textsuperscript{12}~cm\textsuperscript{-2}, which only occurred when the standard operating gate voltage of the technology was surpassed. In cases where a maximum $V_{GS}$~=~0.9~V was respected, the difference between corrected and uncorrected mobility curves was negligible and so ignored.

\par Variable-temperature Hall Effect measurements were collected in a cryostat and dipstick that were custom-built at the Néel Institute for electrical transport measurements, using Stanford Research Systems (SRS) lock-in amplifiers, following the static-field methodology outlined in \cite{elbaz_ESSDERC_2023}. A source current of 10~nA (1~V across a 100~M\textOmega ~series resistor) at a low frequency of 16.783~Hz was supplied via the lock-in through the Hall bar device, limiting observable behavior to the regime where the device resistance is less than the series resistor.

The measurement configurations for both Split C-V and Hall Effect are schematically illustrated in Fig.~\ref{fig:devices}. As shown in Fig.~\ref{fig:devices} (b), to collect C-V of the Hall bars, all 8 channel contacts were shorted, minimizing RC delay, and allowing the full channel to respond to the applied voltage bias and 100~kHz frequency. At room temperature, this shorting was achieved for wafer-level data using a 50-pin probe card. At the die-level, $I_{DS}$-$V_{GS}$ and $C_{GC}$-$V_{GC}$ were collected during independent measurement runs, with the latter performed only after the device was bonded onto a PCB so that all 8 channel contacts could be shorted. Due to different thermalizations of the bare die vs. PCB with the setup, differences in temperature and therefore in $V_{TH}$ between the two measurements were observed below 100~K. In this case, we added a $V_{GS}$ shift no larger than 50~-~55~mV in the C-V when necessary to align $V_{TH}$ of the two curves and better estimate $\mu_{eff}$ of the Hall bar at these lower temperatures. $V_{TH}$ throughout this work is defined as the peak of the second derivative of the $I_{DS}$-$V_{GS}$ and the first derivative of the $C_{GC}$-$V_{GC}$.


\Figure[t!](topskip=0pt, botskip=0pt, midskip=0pt)[width=0.999\columnwidth]{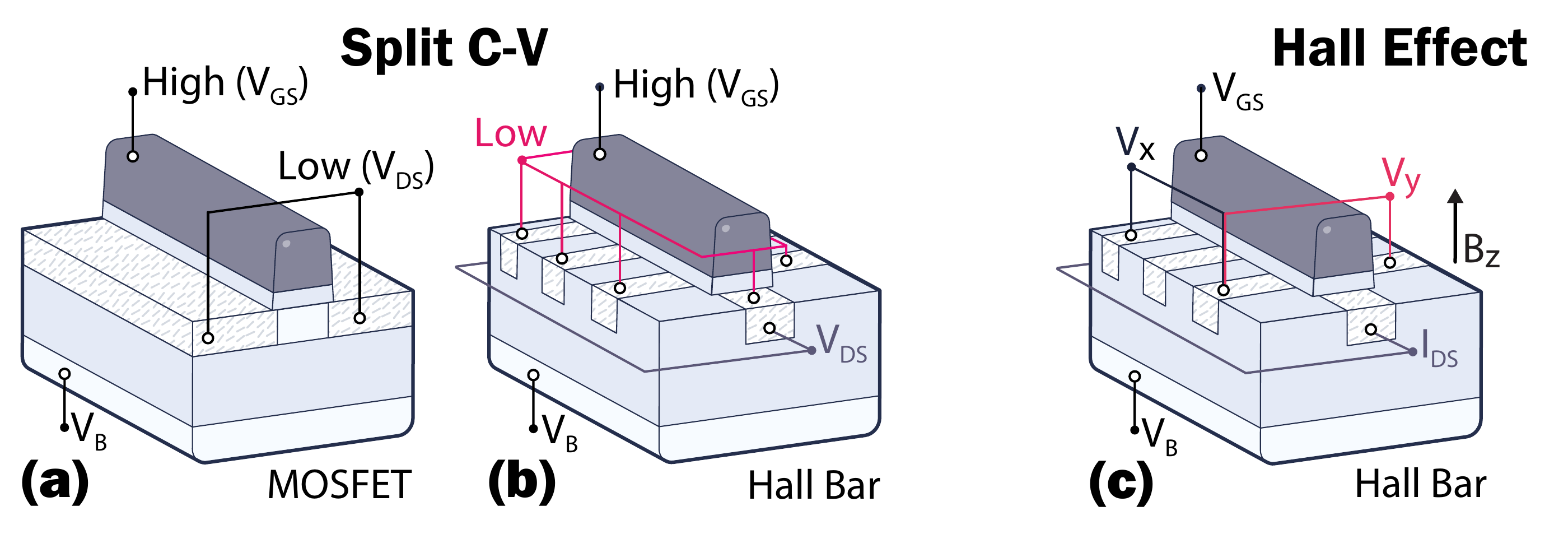}
{Schematic representation of the three measurement configurations studied. (a)~MOSFET ($W$~=~$L$~=~9~\textmu m) configured for Split C-V measurements, with the gate connected to the High terminal ($V_{GS}$) and source and drain to the Low terminal. (b)~Hall bar ($W$~=~2.7~\textmu m, $L$~=~8.37~\textmu m) configured for Split C-V measurements, with the gate connected to the High terminal ($V_{GC}$) and source, drain, and all the voltage probes connected to the Low terminal. (c)~Hall bar configured for Hall Effect measurements, with a longitudinal current $I_{DS}$, transverse voltage $V_y$, longitudinal voltage $V_{x}$, and a perpendicular magnetic field $B_{z}$. In all configurations, a back-gate bias $V_B$ is applied through the buried oxide.\label{fig:devices}}


\section{Results}
\label{sec:results}

\subsection{Wafer-Level Baseline}
\label{sec:baseline}


\Figure[t!](topskip=0pt, botskip=0pt, midskip=0pt)[width=\linewidth]{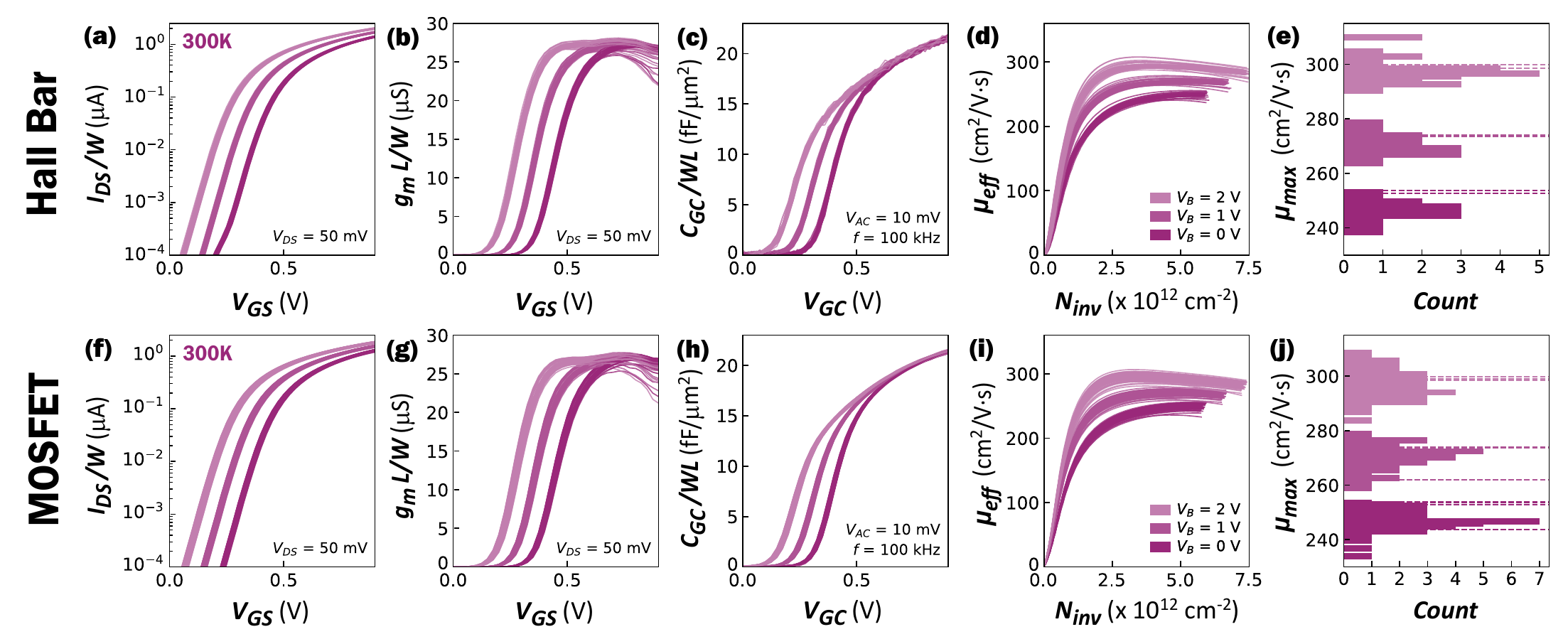}
{Wafer-level electrical characterization at 300~K for Hall bar (a - e) and  MOSFET (f - j) devices. (a, f)~Normalized drain current $I_{DS}/W$ as a function of front gate voltage $V_{GS}$ at $V_{DS}$~=~50~mV. (b, g)~Normalized transconductance $g_mL/W$ as a function of $V_{GS}$. (c, h)~Normalized gate-to-channel capacitance $C_{GC}/WL$ as a function of $V_{GC}$, measured at $V_{AC}$~=~10~mV and f~=~100~kHz. (d, i)~Effective mobility $\mu_{eff}$ extracted via the Split C-V method as a function of inversion carrier density $N_{inv}$. (e, j)~Histograms of the maximum effective mobility $\mu_{max}$ extracted at the wafer level, with dashed lines indicating the corresponding Split C-V $\mu_{max}$ values extracted at the die level (Section \ref{sec:comparison}). Three back-gate biases are shown: $V_B$~=~0~V (dark), $V_B$~=~1~V (medium), and $V_B$~=~2~V (light).\label{fig:wL_300K}}


Fig.~\ref{fig:wL_300K} shows the normalized drain current ($I_{DS}/W$), transconductance  ($g_{m}L/W$), gate-to-channel capacitance ($C_{GC}/WL$), and resultant effective mobility ($\mu_{eff}$) extracted via the Split C-V method, measured at 300~K at the wafer level for both MOSFET and Hall bar devices, across 2 wafers (28 dies per wafer, spread across center, middle and edge). When normalized by device dimensions, both device types display equivalent $I_{DS}$-$V_{GS}$ and $C_{GC}$-$V_{GC}$ characteristics as a function of both front- and back-gate biases, resulting in consistent $\mu_{eff}$ curves across all dies and bias conditions. We observe a matched peak mobility ($\mu_{max}$, Fig.~\ref{fig:wL_300K} (e,~j)) at zero back bias, with a median 247~$\pm$~3.9 and 249~$\pm$~4.3~cm\textsuperscript{2}/Vs for the Hall bar and MOSFET, respectively, that always occurs close to, at, or after the typical maximum operating voltage of the technology ($V_{GS-max}$=~0.9~V), and which corresponds to an inversion density ($N_{inv}$) of 5~-~6~\texttimes ~10\textsuperscript{12}~cm\textsuperscript{-2}. Under back bias ($V_B$), this peak shifts to lower carrier densities in both style of devices, while maintaining a similar level of variability to each other and to the zero-back-bias condition. As a larger range of $N_{inv}$ can be explored when $V_B>0$ while still respecting the $V_{GS-max}$, the mobility peak is more clearly defined for all dies and devices under back bias, and a downturn afterwards in the $\mu$-$N_{inv}$ curve can be seen. An increase in $\mu_{eff}$ is also observed with increasing $V_B$, as carriers are pulled away from the high-$\kappa$ gate oxide/Si channel interface towards the back interface, reducing the impact of interface roughness and oxide defects on carrier scattering \cite{elbaz_M304}. Finally, at a given $V_{B}$, the same $\mu$-$N_{inv}$ slope is observed in both device types for carrier densities below 2~\texttimes ~10\textsuperscript{12}~cm\textsuperscript{-2}, with a tighter spread than that of the peak mobility. This confirms that the MOSFETs and Hall bars share the same transport properties at room temperature, and suggests that the two device types can be directly compared in the remainder of this study. Furthermore, any subsequently shown deviations between Split C-V and the Hall Effect at room temperature are not due to device type or the specific dies selected. 

Fig.~\ref{fig:wL_2K} shows the statistical device performance at 2~K, collected at $V_{DS}$~=~10~mV. Again, the MOSFETs and Hall bars exhibit similar transfer characteristics, with comparable $I_{DS}/W$ and $g_{m}L/W$ as well as similar subthreshold swing ($STS$), threshold voltage ($V_{TH}$) and area-normalized threshold current ($I_{ON} L/W$ at $V_{TH}$) values and variability. While Split C-V is not currently available in wafer-level cryoprobers due to limitations in capacitance data collection, we can still make several inferences about the device carrier mobility from the $I_{DS}$-$V_{GS}$ alone. Increases in $I_{DS}$ and $g_{m}$ are directly related to mobility improvements with decreased temperature, and so a matched $I_{DS}/W$ and $g_{m}L/W$ behavior implies that the two devices also have matched mobilities. Taking into account the reduced $V_{DS}$ at 2K, and after scaling using collected $I_{DS}$-$V_{DS}$ data to $V_{DS}=50$~mV, we observe a three-fold increase in $I_{DS}/W$ at $V_{GS}=0.9$~V ($V_{B}=0$~V) for both devices relative to room temperature. The area-normalized threshold current, (also scaled to $V_{DS}$~=~50~mV,) is reported in Fig.~\ref{fig:wL_2K} (e, j) as a function of $V_B$ and shows good agreement between the two devices. Moreover, $STS$ at cryogenic temperatures below 100~K often deviates from the Boltzmann limit and has been shown to be limited instead by disorder such as surface roughness, crystalline defects and impurities \cite{cryo_STS_Ghibaudo, cryo_STS_Casse}. Matched $STS$, which decreases with applied $V_B$ as the carriers are pulled away from the front interface, further supports the conclusion that at the wafer-level, the two device types have the same average surface roughness and defectivity, and therefore likely have a matched low-temperature mobility behavior.


\Figure[t!](topskip=0pt, botskip=0pt, midskip=0pt)[width=\linewidth]{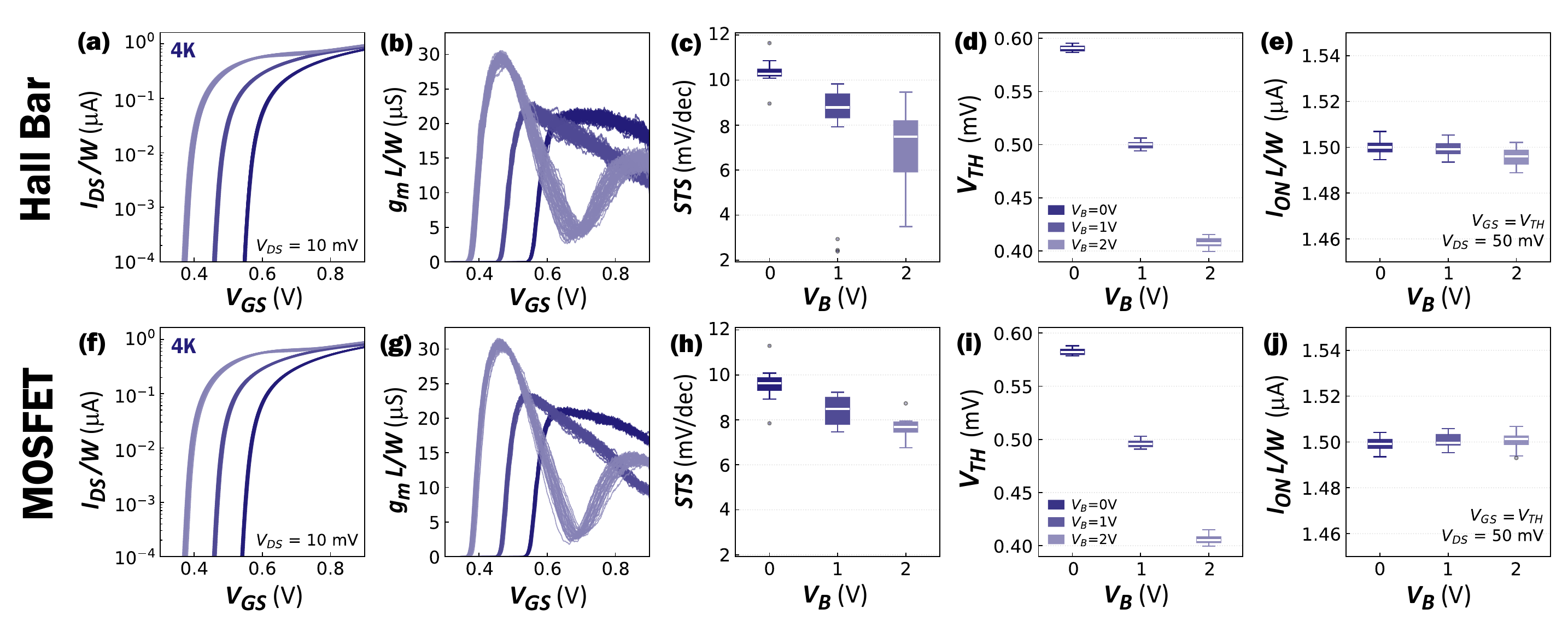}
{Wafer-level statistical characterization at 2~K for Hall bar (a - e) and MOSFET (f - j) devices across 36 dies. (a, f)~Normalized drain current $I_{DS}/W$ as a function of gate voltage $V_{GS}$. (b, g)~Normalized transconductance $g_mL/W$ as a function of $V_{GS}$. (c, h)~Subthreshold swing ($STS$), (d, i)~threshold voltage ($V_{TH}$) and (e, j)~Normalized threshold current ($I_{ON}/LW$) at $V_{TH}$, each extracted as a function of back-gate bias $V_B$. Three back-gate biases are shown: $V_B$~=~0~V (dark), $V_B$~=~1~V (medium), and $V_B$~=~2~V (light)\label{fig:wL_2K}}


\par In contrast to room temperature, applying a forward back bias (FBB) of $V_B$~=~2~V is enough to see a strong dip in the transconductance around $V_{GS}~\approx$~0.65~V (Fig. \ref{fig:wL_2K} (b, f)). This double peak is characteristic of intersubband scattering (ISS) in FD-SOI transistors \cite{BCP_APL_2020, elbaz_M304}. At low inversion densities, the primary conduction channel is sitting at the back-gate interface and as the front-interface inversion channel forms and becomes the primary source of conduction, the two scatter, leading to a temporary drop in mobility and conductance. Here too, the similarities in response to an applied back-gate bias further support matching material characteristics at low-temperature for the two devices; a matched relative increase in maximum conductance, and therefore maximum mobility, is observed for the back- (first peak) and front- (second peak) interfaces under FBB.

\subsection{Split C-V vs. Hall Effect at the Die Level}
\label{sec:comparison}

Die-level measurements were performed on several dies distributed across the center, mid-radius, and edge of the wafer. Die-level Split C-V $\mu_{max}$ collected at 300~K is overlaid as a dashed line in Fig.~\ref{fig:wL_300K} (e, j) to compare with pre-dicing wafer-level data.

\subsubsection{Temperature Dependence}
\label{sec:mosfet_vs_hall}

Fig.~\ref{fig:mobility_T} shows $\mu_{eff}$ as a function of $N_{inv}$ varying the temperature at the die level and at $V_B$~=~0~V for both methods. The overall trend with temperature is consistent between the Hall Effect measured on Hall bars (Fig.~\ref{fig:mobility_T}~(a)) and Split C-V extracted on both MOSFETs (Fig.~\ref{fig:mobility_T}~(b,~c)) and Hall bars alike (Fig.~\ref{fig:mobility_T}~(c)): mobility increases as temperature decreases, driven by the temperature dependence of the phonon scattering contribution. Consistent with the three-fold increase in current we observe at 2K, the peak mobility for both device types increases 3.1\texttimes ~from 300~K to 20~K (3.4\texttimes ~for Hall at 4~K). However, a closer look in Fig.~\ref{fig:splitcv_hallbar} highlights the deviations between the techniques. To compare the two methods, we track the ($x$, $y$) coordinates of the curve maximum, labeled here (peak-$N_{inv}$, $\mu_{max}$), as well as the slopes from a linear fit on either side of the maximum, which we will refer to as the low- and high-$N_{inv}$ slopes. An example at 20~K is shown for both the Hall Effect and Split C-V in Fig.~\ref{fig:mobility_T} (d). Whereas the peak mobility ($\mu_{max}$) is in good agreement between the two methods, and peak-$N_{inv}$ and high-$N_{inv}$ slopes show decent overlap even at warmer temperatures,
the low-$N_{inv}$ slopes diverge noticeably for temperatures~$\ge$~100~K. This significant discrepancy in the low-$N_{inv}$ slope is present for Split C-V performed both on the MOSFET and the Hall bar, suggesting that this limitation is due to the Split C-V method and not the device type. However, as the temperature decreases, the agreement between the two methods improves. By 50~K, the Split C-V extracted on MOSFETs reproduces, within experimental error, the full $\mu_{eff}$($N_{inv}$) behavior measured by the Hall Effect on Hall bars.  


\Figure[t!](topskip=0pt, botskip=0pt, midskip=0pt)[width=0.999\columnwidth]{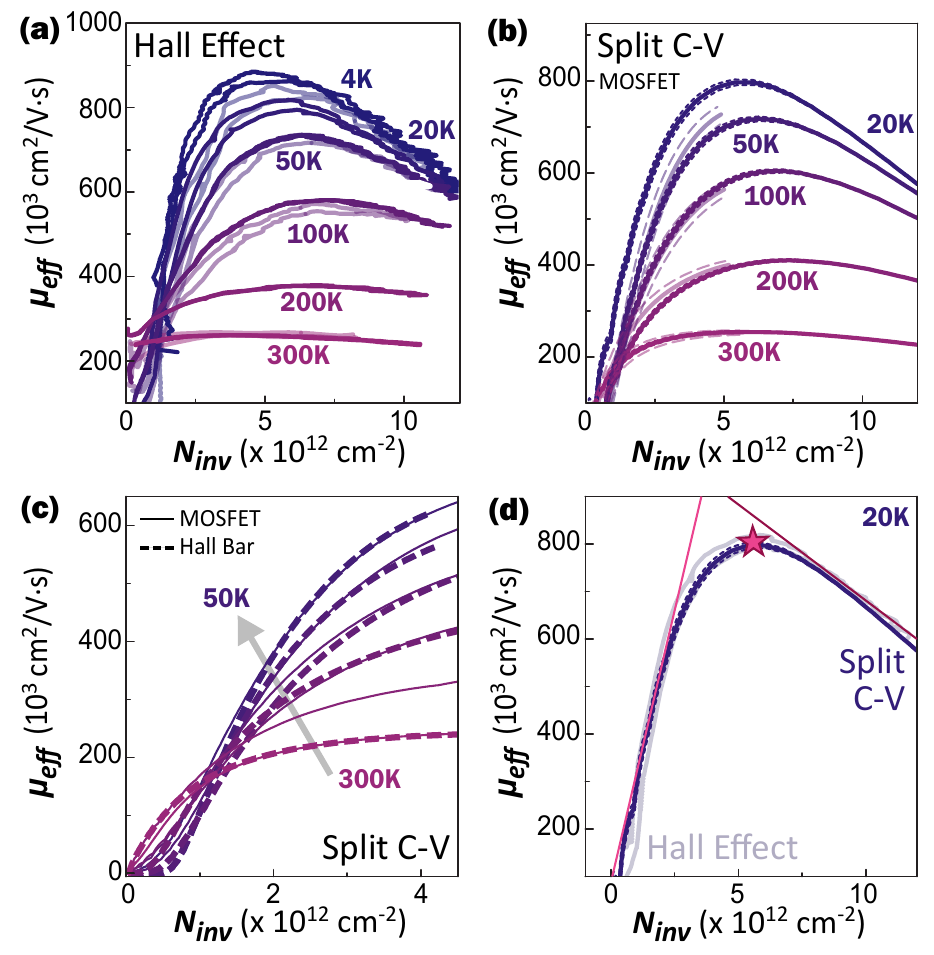}
{(a - c)~Effective mobility $\mu_{eff}$ as a function of inversion carrier density $N_{inv}$ at $V_B$~=~0~V, for (a) the Hall Effect on a Hall bar, (b) Split C-V on a MOSFET and (c) low-$N_{inv}$ Split C-V on both device types. Colors range from blue (low temperature) to pink (high temperature). In (a, b) different line hues correspond to different measured dies. In (b), dotted lines represent possible instrumentation error. Error in (a) is smaller than the variability observed between device and data repeatability, and so is not shown. (c)~Direct comparison of Split C-V on MOSFET (thin, solid) and on a Hall bar (thick, dashed) at $V_B$~=~0~V, from 300~K to 50~K. (d)~Overlay of Split C-V on MOSFET (blue) and Hall Effect on Hall bar (light grey) at 20~K ($V_B$~=~0~V). Star highlights the peak coordinates, (peak-$N_{inv}$, $\mu_{max}$), whereas light/dark pink lines represent linear fits of the low- and high- $N_{inv}$ slopes, respectively, shown in Fig.~\ref{fig:splitcv_hallbar} for all devices, temperatures and methods.\label{fig:mobility_T}}



\Figure[t!](topskip=0pt, botskip=0pt, midskip=0pt)[width=0.999\columnwidth]{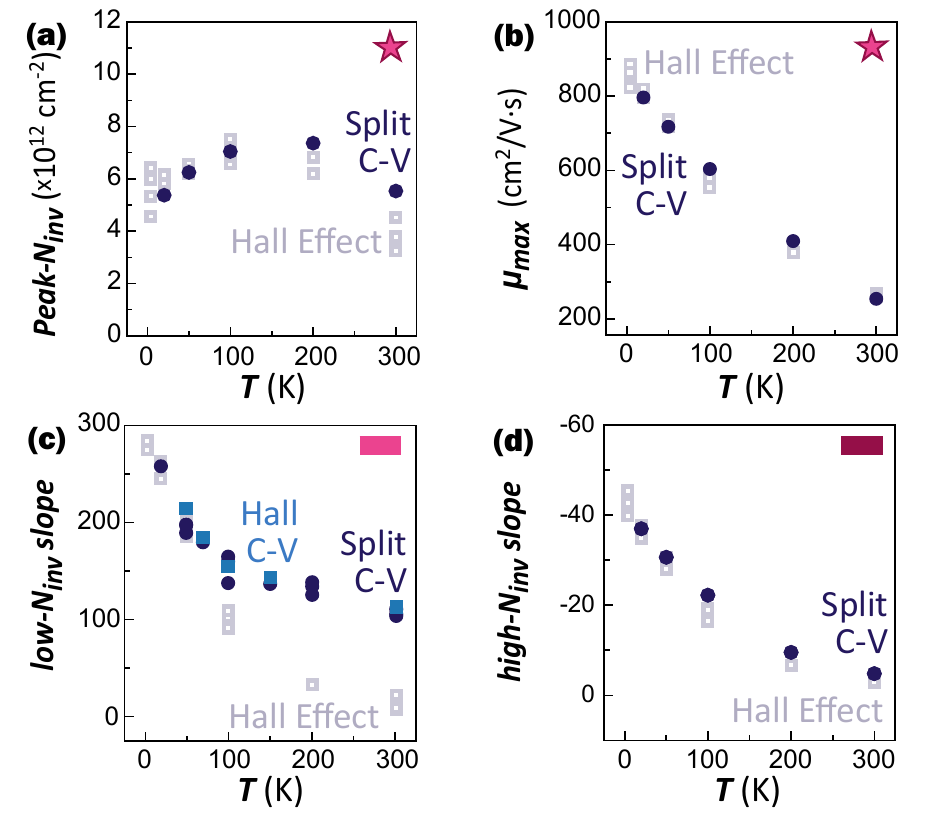}
{Extracted parameters for Split C-V (solid markers) and Hall Effect (open markers). Whereas good matching is observed for most parameters, the low-$N_{inv}$ slope (c) for Split C-V only converges with the Hall Effect at low temperature, irrespective of device type.\label{fig:splitcv_hallbar}}


\subsubsection{Back Bias Dependence}
\label{sec:BG_effect}

When a forward back bias ($V_B$~>~0 for NMOS) is applied during both measurements, the Split C-V and Hall Effect methods recover the same change in shape and increase in peak mobility, as shown in Fig.~\ref{fig:mobility_VB} (a - c). Accounting for the $\approx$~1.2\texttimes ~increase in mobility between 20~K and 4~K (see Fig.~\ref{fig:mobility_T}), the increases in peak mobility with $V_B$ are well matched between the two methods, as well as the effective field ($E_{eff}$) at which these peaks occur. ($E_{eff}$ as a function of front- and back-gate bias was calculated following \cite{ICMTS_2014} with $\eta$~=~0.4, selected for optimal overlap at 300~K). At 50~K, we again observe a matched behavior for the Split C-V of both the Hall bar and MOSFET, validating the MOSFET Split C-V results. This agreement extends our 300~K wafer-level results, where both device types exhibit identical Split C-V  $\mu_{eff}$ curves across all back-gate biases (Fig.~\ref{fig:wL_300K}) and displayed a peak mobility ($\mu_{max}$) that increased with increasing $V_B$.


\Figure[t!](topskip=0pt, botskip=0pt, midskip=0pt)[width=0.999\columnwidth]{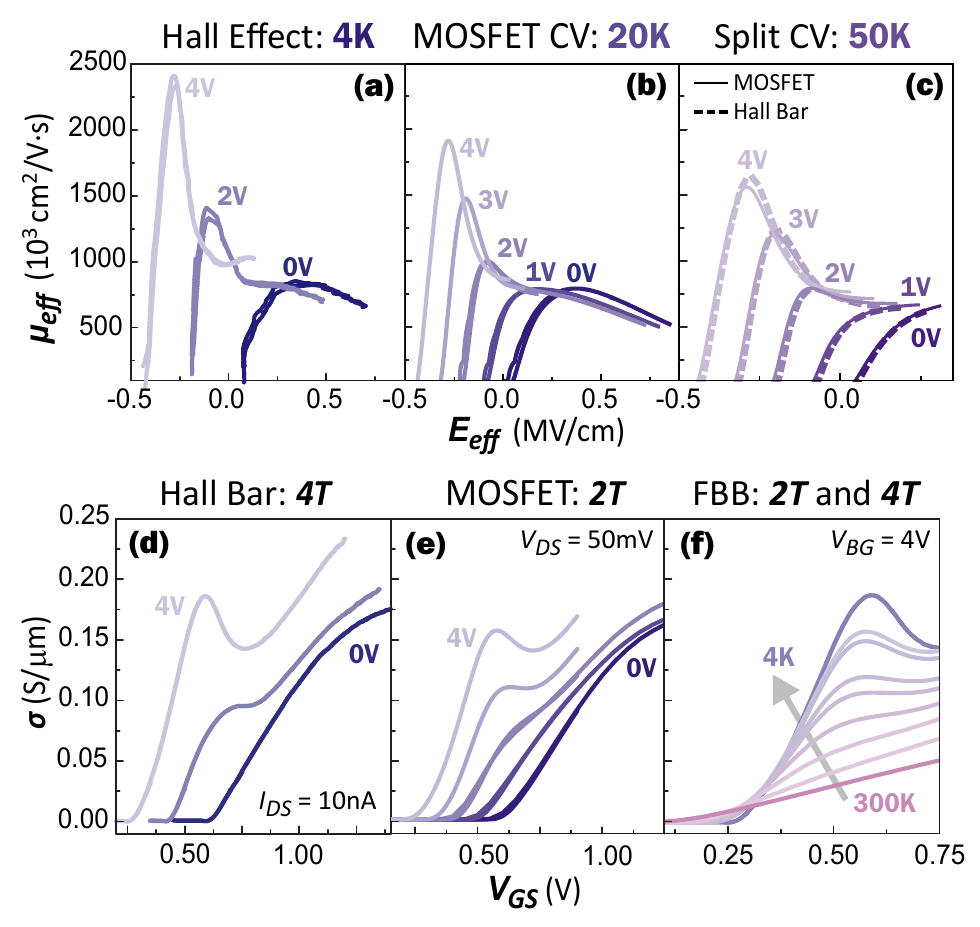}
{Comparison of $\mu_{eff}$ as a function of applied back bias ($V_B$~=~0~V to 4~V, from right to left) for (a) the Hall Effect on a Hall bar at~4~K (b) Split C-V on a MOSFET at~20~K (c) Split C-V on a MOSFET (solid, thin) and Hall bar (dashed, thick) at~50~K from the same die. (d, e) \textit{4T} and \textit{2T} $\sigma$ corresponding to panels (a, b) respectively as a function of applied $V_B$, displaying dips in conductivity due to ISS under larger back biases. (f) Back conduction channel conductivity at $V_B$~=~4~V as a function of temperature, shown at 4~K for Hall Effect (\textit{4T}) and all other temperatures for MOSFET Split C-V (\textit{2T}).\label{fig:mobility_VB}}


Unlike at room temperature and consistent with the wafer-level results at 2~K, which show a non-linear increase in peak $g_m$ under applied back bias from $V_B$~=~0~V to $V_B$~=~2~V, we observe a non-linear increase in peak mobility with both device types and methods at cryogenic temperatures. Whereas there is negligible improvement in peak mobility at $V_B$~=~1~V, we see a dramatic upturn in $\mu_{max}$ starting at $V_B$~=~2~V, such that, at 4K, the Hall Effect peak at $V_B$~=~2~V increases by 64~\% compared to its zero back bias value and nearly doubles again yet from $V_B$~=~2~V to $V_B$~=~4~V. This linear increase in $\mu_{max}$ above $V_{B}$~=~2~V is maintained in the Split C-V results at 20~K and 50~K for both device types. Moreover, at $V_B$~$\ge$~2~V, a change in $\mu_{eff}$ slope as a function of $E_{eff}$ is observed (see Fig. \ref{fig:mobility_VB} (a - b), at $E_{eff}\approx0.1$ for $V_B~=~2$~V) with hints of a second peak appearing at $E_{eff}$~>~0 for very low temperatures and large front- and back-gate biases (see Fig. \ref{fig:mobility_VB} (a) $V_B$~=~4~V). The change in slope and appearance of a second peak in the mobility can both be attributed to the rise and fall of a distinct peak observed in both the \textit{2T} and \textit{4T} conductivity curves during the MOSFET Split C-V and the Hall Effect measurements, respectively (see Fig.~\ref{fig:mobility_VB} (d - e)). This behavior is consistent with the cryogenic wafer-level $g_m~L/W$ data (Fig.~\ref{fig:wL_2K}), where a second transconductance peak is observed at $V_B$~=~2~V, and as discussed above, is indicative of the onset of two-channel conduction and suggests the presence of ISS. The intensity of the back channel contribution to the conductivity increases as the sample is cooled (see Fig.~\ref{fig:mobility_VB} (f)). As we previously reported \cite{elbaz_M304}, room vs. low temperature TCAD simulations support this fact: at peak mobility, the amount of electron density appearing in the back half of the channel under FBB as compared to $V_B$~=~0~V increases as temperatures decrease. Thus, the relative improvements in $\mu_{max}$ by shifting the carriers away from the rough and defective front interface during applied FBB also increases with decreasing temperature.

\section{Discussion}
\label{sec:discussion}

\subsubsection{Wafer-Level Effective Mobility at 2~K}
\label{sec:linear_fit}

At room temperature, the back gate in FD-SOI provides dynamic control of $V_{TH}$, enhancing performance and reducing power consumption \cite{Ong_RFIC_2018, Klemt_npj_2023}. Forward back biasing (FBB) is an important ally for cryo-CMOS circuits and qubits alike. At cryogenic temperatures, the increase in $V_{TH}$ with plunging temperatures can be advantageously compensated for by FBB in cryoelectronic circuits \cite{2024_IEDM_BCP}. This is an important advantage considering that the power restrictions imposed on quantum processors necessitates a low operating $V_{TH}$ \cite{Bohuslavskyi_2018}. For the common, commercially available, front-gate oxides from ST Microelectronics and GlobalFoundries, typically referred to as GO1 ($t$ < 2~nm) and GO2 ($t_{ox} \approx$ 3.4~–~3.8~nm), one can recover the room-temperature $V_{TH}$ at 4~K with an applied $V_{B}$ of around 1.7~V and 0.9~V, respectively \cite{BCP_2020}. As discussed above, the back gate can also be leveraged to control the vertical position within the Si channel in which conduction occurs, shielding the carriers from inherent defects at the front-gate Si/SiO\textsubscript{2} interface and improving their mobility \cite{BCP_eurosoi_2020, BCP_SSE_2021, elbaz_M304}. In a qubit, this translates to controlling the position of the quantum dot and reducing the charge-noise associated with interface traps \cite{Spence_PRApp_2023, 2026_IEDM_Arnaud}. An ability to measure, at scale, low-temperature mobility behavior at other back biases is therefore highly relevant in the development of qubits and their controls systems based on FD-SOI technologies. 

\par Until capacitance collection is available on the wafer-level, estimates of mobility at scale are currently limited to models such as the the Y-function method \cite{Ghibaudo_88} which extracts the low-field mobility ($\mu_0$), or the linear approximation   

\begin{equation}
    eN_{inv}~=~C_{ox}(V_{GS} - V_{TH})
    \label{lin.approx}
\end{equation}

where \textit{e} is the elementary charge and $C_{ox}$ is the gate oxide capacitance \cite{Schroder_2015}, and which is most valid in the strong inversion regime. However, these are known to be rough estimates, and in the latter case can lead to overestimation in mobility as great at 30~\% \cite{2024_Intel_CWP_SiGe}. In our case, Fig. \ref{fig:CWP_u_eff} shows the application of these known methods to the MOSFET wafer-level data. Whereas applying the Y-function gives somewhat reasonable values at $V_{B}~=~0~V$ compared to the Hall Effect at 4~K (Fig. \ref{fig:CWP_u_eff} (d)), with a median 977~$\pm$~10~cm\textsuperscript{2}/Vs compared to $\approx$~874~$\pm$~10~cm\textsuperscript{2}/Vs for the Hall Effect, the appearance of a second conduction channel and strong ISS at deep cryogenic temperatures greatly modifies the linearity of the $I_{DS}$-$V_{GS}$ in the subthreshold regime \cite{Shin_SSE_2015}, rendering the original Y-function unsuitable; a blind application of this method yields mobilities that are off by much more than the 11~\% seen at $V_{B}$~=~0~V and suggest a decrease in mobility at the larger back-gate biases. As shown in Fig. \ref{fig:CWP_u_eff} (b, e), the linear approximation (taking $C_{ox}$~=~2.22~\textmu F/cm\textsuperscript{2} from the measured \textit{EOT} of 1.55~nm) fares a bit better than the Y-function method but also does not well reproduce the behavior under applied back bias. Benchmarking to the Hall Effect at 4~K, we observe a difference in $\mu_{max}$ that increases from 2.7~\% for $V_B$~=~0~V to 14.5~\% and 42.7~\% for $V_B$~=~2~V and $V_B$~=~4~V, respectively. The best agreement with the Hall Effect data at 4~K, comes instead from performing an extrapolation of the carrier density evolution with temperature to 2~K, for each back gate value, from the variable-temperature C-V data collected on the MOSFETs reported above (Fig. \ref{fig:mobility_T}). In Fig. \ref{fig:CWP_u_eff} (c, f), the full mobility curves produced more closely resemble the 4~K Hall data for all back biases shown, with excellent matching of $\mu_{max}$ both at $V_{B}$~=~0~V and $V_{B}$~=~2~V (2.3~\%, 2.9~\% and 11.8~\% difference when compared to the Hall Effect for $V_{B}$~=~0~V, $V_{B}$~=~2~V and $V_{B}$~=~4~V, respectively). We note that the estimated mobility curves under FBB appear shifted from the Hall curves by $N_{inv}\approx$~0.5~\texttimes ~10\textsuperscript{12}~cm\textsuperscript{-2}, and given the differences in threshold observed for $I_{DS}$-$V_{GS}$ and $C_{GC}$-$V_{GC}$ \cite{Ghibaudo_SSE_2003}, further fine-tuning to the $V_{TH}$ matching algorithm that we use when applying a Split C-V type analysis with the extrapolated $N_{inv}$-$V_{GC}$ may further improve these results.


\Figure[t!](topskip=0pt, botskip=0pt, midskip=0pt)[width=0.999\columnwidth]{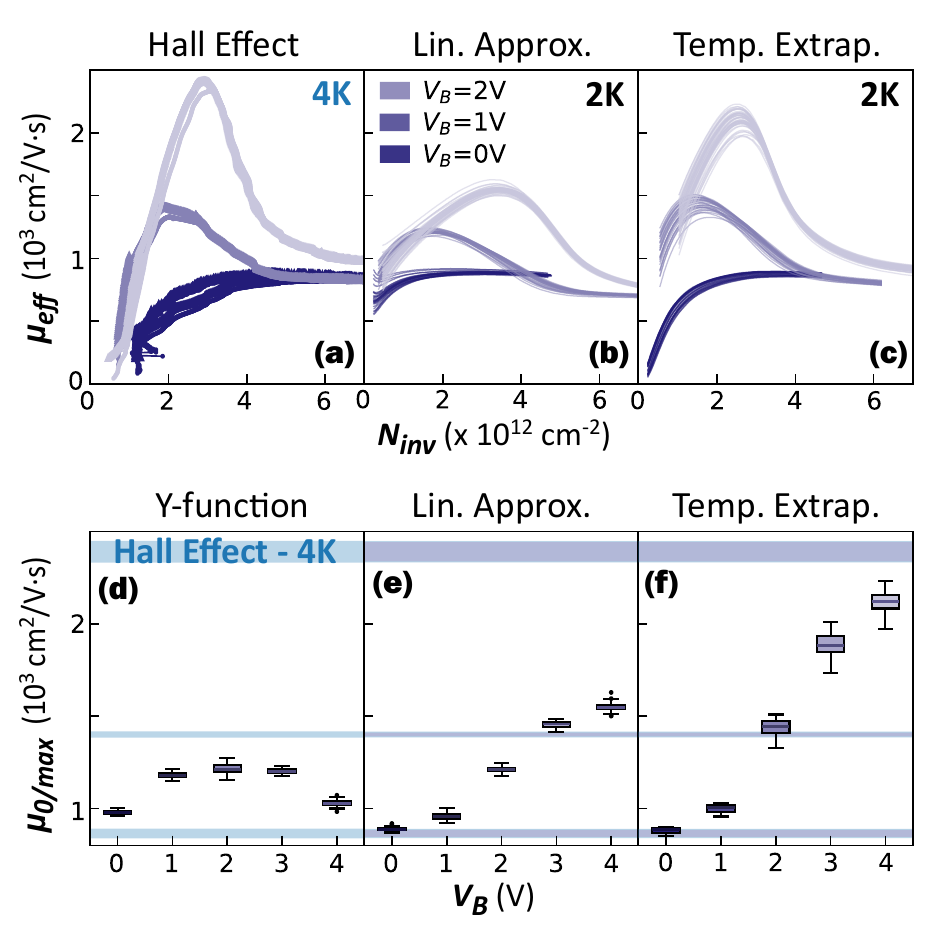}
{(a - c)  $\mu_{eff}$ vs. $N_{inv}$ applying $V_B$~=~0, 2 and 4~V, for (a) the Hall Effect at 4~K (b) wafer-level estimation at 2~K using the standard linear approximation in equation (1), and (c) wafer-level estimation at 2~K using extrapolation from variable-temperature C-V at the die level. (d-f) wafer-level $\mu_{0}$ and peak mobility ($\mu_{max}$) at 2~K as a function of back bias for (d) the Y-function method, (e) standard linear approximation, (f) extrapolation from variable-temperature C-V at the die level. A comparison to Hall Effect $\mu_{max}$ range from panel (a) overlaid in blue for $V_B$~=~0, 2 and 4~V.\label{fig:CWP_u_eff}}


\subsubsection{Peak Mobility and Benchmarking}
\label{sec:Benchmarking}

Fig.~\ref{fig:peak_mobility} (a, b) show the log-log peak mobility ($\mu_{max}$) as a function of temperature at zero back bias for the Hall Effect and Split C-V, along with the median, wafer-level estimation at 2~K. In (a), we consider solely the data from this work and in (b) we compare these Split C-V results to previously published data from our group on standard 28~nm FD-SOI wafers sharing the same gate stack and process, as well as to results from the GlobalFoundries 22FDX$^{\text{TM}}$ platform on a similarly sized MOSFET with a slightly thinner gate oxide \cite{BCP_SSE_2021, elbaz_M304}. In Fig.~\ref{fig:peak_mobility} (c, d), we plot the same data for both platforms and methods, but at $V_B$~=~2~V and $V_B$~=~4~V, where the peak mobility is better defined, even when $V_{GS-max}$ = 0.9~V is respected. When comparing $\mu_{max}$ across all three methods (Split C-V on MOSFET, Split C-V on Hall bar, and Hall Effect), the results are in good agreement: all three techniques show the same mobility behavior as a function of temperature for this gate stack, confirming that Split C-V on MOSFETs is a reliable approximation for the Hall Effect at all temperatures when considering $\mu_{max}$. Furthermore, we see that the peak mobility values align well with data from the established FD-SOI platforms, confirming that the die-level devices used in this study are representative, at the full range of temperatures studied. It is worth noting that the slightly lower mobilities in 22FDX$^{\text{TM}}$ are a direct result of the slightly thinner gate-oxide stack (\textit{EOT} of 1.35~nm vs. 1.55~nm) but that under sufficient forward back bias, the behavior of the two technologies begins to merge. Finally, the median value we have at 2~K, combining wafer-level $I_D-V_G$ with die-level, variable-temperature Split C-V extrapolation, matches the observed trends nicely. 


\Figure[t!](topskip=0pt, botskip=0pt, midskip=0pt)[width=0.999\columnwidth]{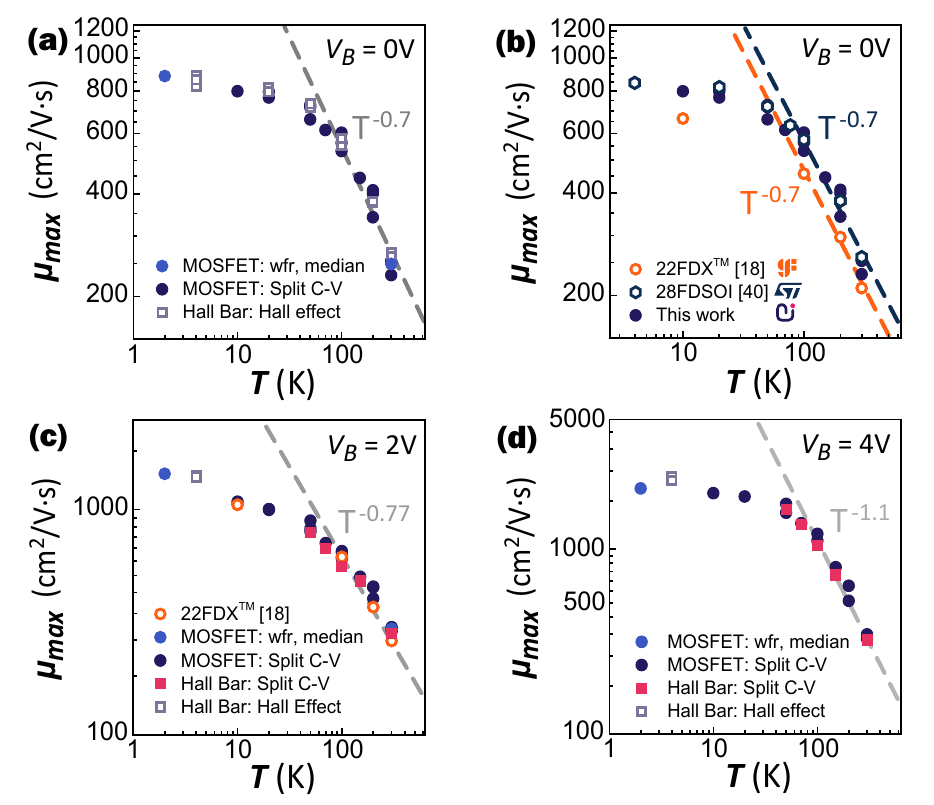}
{Peak mobility ($\mu_{max}$) as a function of temperature on a log-log scale, for MOSFET Split C-V (filled circles), Hall bar Split C-V (filled squares), and Hall Effect on Hall bar (open squares) for (a)-(b)~$V_B$~=~0~V, (c)~$V_B$~=~2~V and (d)~$V_B$~=~0~V. In all panels, a dashed line representing the $T^{-\gamma}$ fit is added to guide the eye.
\label{fig:peak_mobility}}


As has been previously reported, $\mu_{max}$ follows a power-law dependence, $\mu_{max} \propto T^{-\gamma}$, above $\sim$100~K when it is limited by phonon scattering. We observe a temperature dependence coefficient ($\gamma$) that increases from 0.7 to 1.1 as a forward back bias is applied. The steeper log-log slope at higher back-gate biases is consistent with the primary conduction channel sitting at the back interface at the maximum mobility condition \cite{elbaz_M304}. When the carriers are located far away from the disordered high-$\kappa$ gate oxide, which contributes to remote Coulomb and phonon scattering, a temperature dependence coefficient characteristic of SOI technologies with an SiO\textsubscript{2} gate oxide ($\gamma\sim$~1) is instead observed \cite{Koyama_SSE_2013}. The alignment of the two techniques further suggests that the MOSFET Split C-V in our previous works, which was performed on a range of FD-SOI gate stacks and back biases, is a good indicator of defectivity and surface roughness within said gate stacks. Overall, we find that Split C-V provides a fast and reliable method for measuring mobility in FD-SOI on the die-level and when this variable-temperature data is extrapolated to 2~K, it can also provide easy access to a scalable, wafer-level, process monitor, providing highly relevant information for cryoelectronic and qubit operation under both zero and forward back bias conditions.

\section{Conclusion}
In this work we have demonstrated, for the first time, the extraction of Split C-V mobility on 28~nm FD-SOI Hall bars, enabling a more direct comparison between the Split C-V and Hall Effect methods than has previously been possible. Three main conclusions can be drawn: (i) the Split C-V method produces the same results on a MOSFET as it does on a Hall bar, irrespective of temperature and back bias (ii) whereas the Split C-V method shows limitations at room temperature in the low-$N_{inv}$ regime, with deviations between the two methods observed at as high as 5~\texttimes ~10\textsuperscript{12}~cm\textsuperscript{-2}, the agreement with the Hall Effect mobility improves significantly upon cooling; by $\sim$50~K, the Split C-V reproduces the full Hall Effect mobility curve within experimental error, including at lower carrier densities (0.5~-~3~\texttimes ~10\textsuperscript{12}~cm\textsuperscript{-2}), (iii) for temperatures above $\sim$100~K, where phonon scattering dominates $\mu_{max}$, both methods reliably characterize the peak mobility of this gate stack. The $\mu_{max}$ values we measure are consistent with previously published Split C-V results on similar devices from mainstream FD-SOI foundries, strengthening the conclusions of this previous work. Finally, variable-temperature C-V measurements on the die-level allows for extrapolation to 2~K and thus a better estimation of the wafer-level mobility than the standard linear approximation or Y-function methods. Together, these results open the path towards a scalable and accessible cryogenic mobility monitor for the development of Si spin qubit processors, where defect density and interface quality are critical parameters.

\section*{Acknowledgment}
This work was supported by the European Innovation Council (MCSQUARE, EIC transition grant number 101136414). A special thanks to Franck Barzic and Sylvain Sausse for their aid in operating the probers, to Victor Doebele, Thomas Latella and Christophe Eymard for their support with cryogenics as well as Mehdi Amara, Didier Dufeu and Éric Eyraud at the Néel Institute for their technical support with the cryogenic setup used in the Hall measurements.

\EOD

\end{document}